\documentclass[11pt,a4paper]{article}

\usepackage[utf8]{inputenc}
\usepackage[T1]{fontenc}
\usepackage{lmodern}
\usepackage[margin=2.5cm]{geometry}
\usepackage{amsmath,amssymb}
\usepackage{array}
\usepackage{enumitem}
\usepackage{microtype}
\usepackage{graphicx}
\usepackage{tikz}
\usetikzlibrary{arrows.meta,positioning,calc}
\usepackage[colorlinks=true,linkcolor=blue!50!black,citecolor=blue!50!black,urlcolor=blue!50!black]{hyperref}

\usepackage{booktabs}

\setlist{itemsep=2pt,topsep=4pt}
\newcommand{\code}[1]{\texttt{#1}}
\newcommand{\MiB}{\,MiB}

\definecolor{accent}{RGB}{42,120,214}
\definecolor{muted}{RGB}{196,194,180}

\title{3DGS Compression Framework:\\ A Tutorial for the curious }
\author{Hamed Rezazadegan Tavakoli}
\date{December 2026}

\begin{document}
\maketitle

\begin{abstract}
3DGSComp is a small, readable codec built to teach how 3D Gaussian Splatting (3DGS)~\cite{kerbl2023} scenes are compressed, using simple, well-known building blocks rather than state-of-the-art tools. 
The framework is developed as part of an effort for tutoring compression of 3D data. To this end, a simple framework is set. The pipeline applies per-channel affine quantization with attribute-specific bit depths, an optional smallest-three quaternion transform, and per-channel static rANS entropy coding. The framework demonstrates how the bitstream in a real codec may form. Hence, the output is a NAL-unit bitstream modelled on the high-level syntax of video codecs: typed, size-prefixed units that a decoder can skip, which keeps the format forward-compatible. Because our purpose is educational, the codec is deliberately simple and hardware-friendly: integer-only entropy decoding, a fixed 32-bit rANS state, and independent channels. You could find the source code regarding this tutorial at \url{https://github.com/hrtavakoli/3DGSComp}

 
\end{abstract}

\section{Introduction}

A trained 3DGS scene with $10^5$ to $10^6$ Gaussians takes tens to hundreds of megabytes in float32, which limits storage, streaming and on-device use. Each Gaussian carries a position, opacity, log-scale, rotation quaternion and spherical-harmonic (SH) colour coefficients up to degree 3 (48 colour floats, 62 floats per splat including the normals field of the PLY layout). How could we reduce the amount of data for representing a 3DGS scnene?

This  documents seeks to address this question as a tutorial for beginners. It is more suited for someone who would like to get exposed to some terminologies and functioning of a simple codec from start to the end (pipeline process, high-level syntax, encoding and decoding). You will learn about
\begin{itemize}
  \item A staged pipeline (quantize, transform, entropy-code) in which each stage can be switched and tested independently.
    \item A compact quaternion representation (smallest-three) with a canonical-sign rule that makes the transform exact up to float error.
  \item A NAL-unit container, the High-Level Syntax (HLS), that separates codec configuration (SPS), per-attribute payloads (CAU) and preprocessing metadata (SIDECAR).
  \item The encode and decode process from a 3DGS .Ply file to bitstream and back to 3DGS.
\end{itemize}

\section{Framework Overview}

\begin{figure}[t]
\centering
\resizebox{\linewidth}{!}{%
\begin{tikzpicture}[
  box/.style={draw=black!55,rounded corners=3pt,minimum width=2.5cm,minimum height=1.1cm,align=center,font=\small},
  lossy/.style={box,draw=accent,fill=accent!12,very thick},
  opt/.style={box,dashed},
  arr/.style={-{Stealth[length=2mm]},draw=black!55}]
  \node[font=\footnotesize\bfseries,text=black!60] at (-1.0,1.7) {ENCODER};
  \node[box] (e1) at (0,0) {\textbf{Load PLY}\\[-1pt]{\scriptsize float arrays}};
  \node[opt] (e2) at (3.2,0) {\textbf{Smallest-3}\\[-1pt]{\scriptsize 4 to 3 channels}};
  \node[lossy] (e3) at (6.4,0) {\textbf{Quantize}\\[-1pt]{\scriptsize $b$ bits/channel}};
  \node[box] (e4) at (9.6,0) {\textbf{rANS encode}\\[-1pt]{\scriptsize static tables}};
  \node[box] (e5) at (12.8,0) {\textbf{NAL pack}\\[-1pt]{\scriptsize SPS + CAU units}};
  \draw[arr] (e1) -- (e2); \draw[arr] (e2) -- (e3); \draw[arr] (e3) -- (e4); \draw[arr] (e4) -- (e5);
  \node[font=\footnotesize\bfseries,text=black!60] at (-1.0,-3.2) {DECODER};
  \node[box] (d1) at (0,-4.5) {\textbf{Write PLY}\\[-1pt]{\scriptsize decoded splats}};
  \node[opt] (d2) at (3.2,-4.5) {\textbf{Rebuild quat.}\\[-1pt]{\scriptsize from rotDrop}};
  \node[lossy] (d3) at (6.4,-4.5) {\textbf{Dequantize}\\[-1pt]{\scriptsize inverse mapping}};
  \node[box] (d4) at (9.6,-4.5) {\textbf{rANS decode}\\[-1pt]{\scriptsize table lookup}};
  \node[box] (d5) at (12.8,-4.5) {\textbf{NAL parse}\\[-1pt]{\scriptsize skips unknown}};
  \draw[arr] (d5) -- (d4); \draw[arr] (d4) -- (d3); \draw[arr] (d3) -- (d2); \draw[arr] (d2) -- (d1);
  \draw[arr] (e5) -- node[right,font=\scriptsize,text=black!60]{\code{.3dgc} file} (d5);
  \draw[arr,dashed] (e2) -- node[right,font=\scriptsize,text=black!60]{rotDrop sidecar, in the file} (d2);
\end{tikzpicture}}
\caption{Encoder (top, left to right) and decoder (bottom, right to left). The two rows line up stage for stage. The accent marks quantization, the only step that discards information; dashed boxes are optional (smallest-three).}
\label{fig:pipeline}
\end{figure}
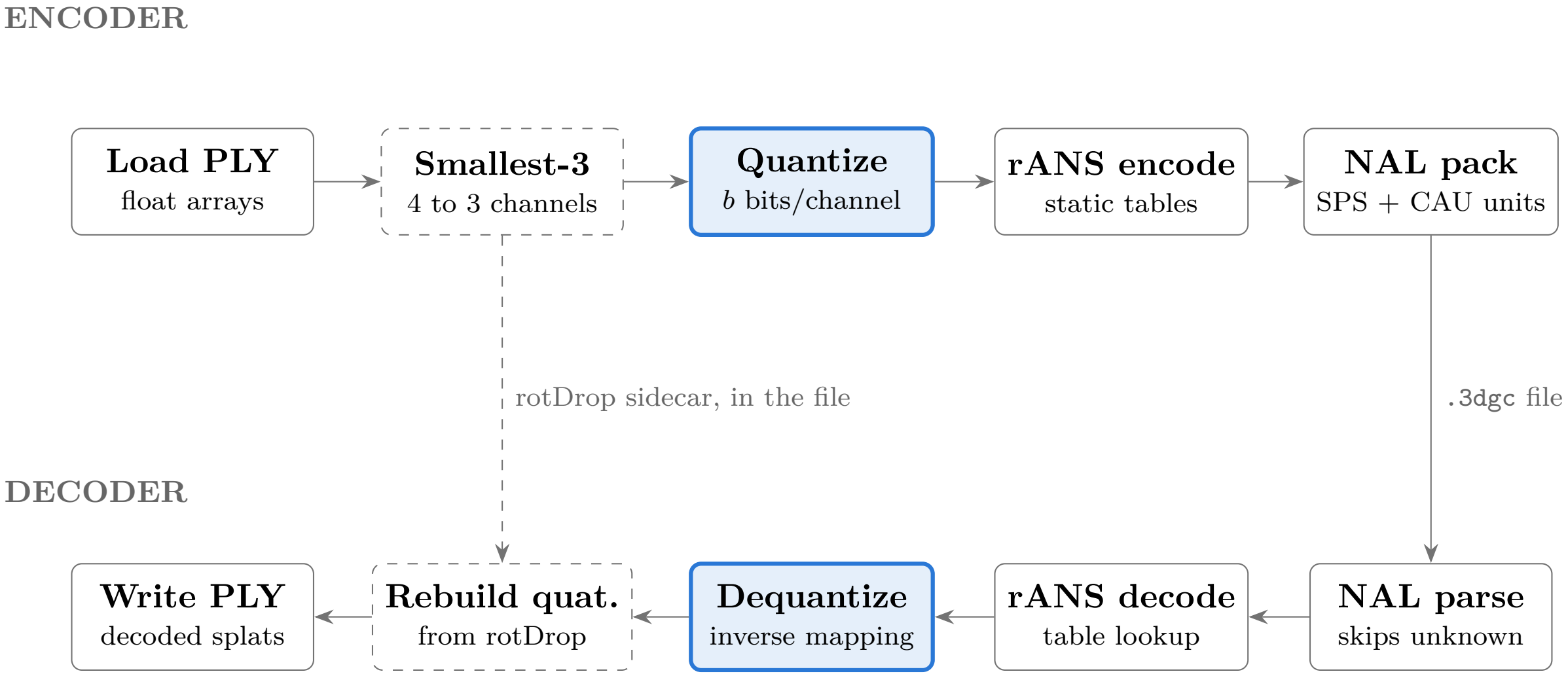

Encoding is a fixed sequence of stages; decoding runs the same stages in reverse. 
Figure~\ref{fig:pipeline} depicts the pipeline. The pipeline consists of two main stages, quantization and entropy coding, and one optional, small-three, stage. The encoder processes the data in the following order:

\begin{enumerate}
  \item \textbf{Load.} A tinyply-based loader~\cite{tinyply} reads the PLY into a structure-of-arrays \code{GaussianCloud} (positions, normals, DC colour, SH rest, opacity, log-scale, quaternion).
  \item \textbf{Preprocess (optional).} The smallest-three transform reduces each quaternion from 4 channels to 3 and emits a 1-byte-per-point sidecar.
  \item \textbf{Quantize.} Each channel is mapped to an integer of 1 to 16 bits with its own $[\mathrm{lo},\mathrm{hi}]$ range. Bit depth is chosen per attribute.
  \item \textbf{Entropy-code.} Each channel gets its own static frequency table and byte-oriented rANS stream.
  \item \textbf{Pack.} Units are written as START, SPS, seven CAUs, an optional SIDECAR and END.
\end{enumerate}

The decoder parses the units sequentially, rebuilds the frequency tables, decodes each channel, dequantizes, and applies the inverse preprocessing. All integers are little-endian, and there is no alignment padding.

You can now compile and run the companion code. In the rest of this tutorial, we walk through each module and briefly discuss the design choices behind it. We close with the design of the bitstream itself.

\begin{table}[t]
\centering
\small
\begin{tabular}{@{}ll@{}}
\toprule
Module & Responsibility \\
\midrule
\code{ply\_loader}, \code{cloud\_io} & PLY read/write; legacy flat format \\
\code{preprocess} & smallest-three quaternion transform \\
\code{prediction} & Morton sort, delta + zigzag (experimental) \\
\code{quantization} & affine quantizer, per-attribute bit depths \\
\code{entropy}, \code{rans\_byte.h} & frequency normalization, rANS coder \\
\code{bitstream} & NAL-unit writer and reader \\
\bottomrule
\end{tabular}
\caption{Source modules and their roles.}
\end{table}

\section{Quantization and Transforms}

\subsection{Per-channel affine quantization}

In our compression pipeline, we adopt per-channel affine quantization.
Every float channel $c$ is mapped to a $b$-bit code using its own observed range, so a narrow axis does not waste code space on a wide one:
\begin{align}
  q  &= \operatorname{clamp}\!\Big(\operatorname{round}\!\Big(\frac{v-\mathrm{lo}_c}{\mathrm{hi}_c-\mathrm{lo}_c}\,(2^b-1)\Big),\,0,\,2^b-1\Big),\\
  v' &= \frac{q}{2^b-1}\,(\mathrm{hi}_c-\mathrm{lo}_c)+\mathrm{lo}_c .
\end{align}
The worst-case error is half a step, $(\mathrm{hi}-\mathrm{lo})/(2(2^b-1))$. 

Bit depth is set per attribute. The defaults in \code{AttributeBits} follow the assumption that geometry deserves more precision than view-dependent colour:

\begin{table}[h]
\centering
\small
\begin{tabular}{@{}lcc@{}}
\toprule
Attribute & Channels & Default bits \\
\midrule
Positions & 3 & 16 \\
Normals & 3 & 8 \\
DC colour & 3 & 4 \\
SH rest & 0 / 9 / 24 / 45 & 4 \\
Opacity (logit) & 1 & 8 \\
Log-scale & 3 & 12 \\
Rotation & 4 (3 with smallest-three) & 12 \\
\bottomrule
\end{tabular}
\caption{Default per-attribute bit depths.}
\end{table}

These defaults are hand-chosen, not tuned against a rendering metric. To obtain optimum quantization for a scene or set of Gaussian, one may consider an optimization step to ensure optimum bitdepth.

\subsection{Principles of the quantization}

Quantization is the only lossy step in the codec. It replaces a 32-bit float by one of $2^b$ evenly spaced levels, so the value costs at most $b$ bits instead of 32 and is wrong by at most half the spacing. Everything downstream (rANS, the container) is exact, so the whole rate--distortion trade-off is set here, by the choice of $b$ for each attribute.

\paragraph{A uniform scalar quantizer.} The range $[\mathrm{lo},\mathrm{hi}]$ of a channel is cut into $2^b-1$ equal intervals of width
\begin{equation}
  \Delta = \frac{\mathrm{hi}-\mathrm{lo}}{2^b-1}.
\end{equation}
Each value is rounded to the nearest level, so the error $e=v'-v$ lies in $[-\Delta/2,+\Delta/2]$. If values are spread uniformly across an interval, the error is 
\begin{equation}
  \mathrm{MSE}=\frac{\Delta^2}{12}.
\end{equation}
Each extra bit halves $\Delta$, so it halves the error (about 6\,dB less noise) and costs one more bit per value before entropy coding. This is the knob the codec turns: high $b$ where errors are visible, low $b$ where they are not.

\paragraph{Why the range is taken per channel.} The step size depends on $\mathrm{hi}-\mathrm{lo}$, so the quantizer measures the exact minimum and maximum of each channel and stores them (8 bytes per channel). With one range for all of $x$, $y$ and $z$, the narrowest axis would use only a fraction of its levels. The cost is sensitivity to outliers: one far-away splat stretches the range and coarsens $\Delta$ for every other splat. 

\paragraph{Quantizing in the trained domain.} In this tutorial, we quantize the values as stored in the original domain, as in the PLY, without converting them first, i.e., without applying a transform. Scales are log-scales, so a uniform step is a constant multiplicative error on the real size (about $e^{\pm\Delta/2}$). Opacity is a logit, and the sigmoid flattens its ends, so the same logit error changes alpha least for nearly opaque and nearly transparent splats. Positions are in world units, so the absolute error is the same everywhere in the scene. While this keeps the codec free of nonlinear transforms, there may be room for further compression by tuning each domain separately or employing a proper transform prior to quantization.

\paragraph{Bit allocation.} We give each attribute its own bit width $b$, because errors affect a render differently: a position error moves the splat, while a high-order SH error only slightly changes colour at some view angles. The 4-bit budget for DC colour and SH is tight, so allocation matters. Ideally, we would optimize the allocation directly against image quality. Since rendering inside the loop is costly, we instead use reconstruction error as a proxy.

\paragraph{Interaction with entropy coding.} The codes stored after quantization are integers whose histogram is rarely flat. The rANS stage spends about the entropy of that histogram, not $b$ bits, so lowering $b$ helps twice: $\Delta$ grows, and the alphabet shrinks. The example in Section~\ref{sec:experiments} demonstrates how a quantized scene drops from 8.24 \, MB to 6.35 \, MB at 8 bits once entropy-coded.

\subsection{Smallest-three rotation transform}

Now, let us add a small optional transform to the pipeline. A unit quaternion has three degrees of freedom, and storing only its three smallest components is a known technique for quaternion compression~\cite{fiedler2015}. For each splat the encoder finds the component $k$ with the largest magnitude, flips the sign of the whole quaternion if $q_k$ is negative ($q$ and $-q$ are the same rotation), drops $q_k$, and stores the other three scaled by $\sqrt2$. The index $k$ (2 bits of information) goes in a SIDECAR unit, one byte per splat; with only four symbols, it entropy codes well below one byte. The decoder divides the stored values by $\sqrt2$ to get $a,b,c$ and recovers the dropped component from the unit-norm constraint:
\begin{equation}
  q_k=\sqrt{\max\!\big(0,\;1-a^2-b^2-c^2\big)} .
\end{equation}
Because the dropped component is the largest, $|q_k|\ge 1/2$ and the remaining three are bounded by $1/\sqrt2$ in magnitude. The square root is therefore well conditioned: for exact inputs its argument is $q_k^2 \ge 1/4$, and the $\max$ keeps it real when quantization noise pushes the sum slightly above one. The result is 25\% fewer rotation channels, and the three stored values use the full quantizer range, so their quantization error is divided by $\sqrt2$ on decode. The decoder does not renormalize, so quantization error shows up as a slightly non-unit quaternion; a renderer normally normalizes before use.

\subsection{Spatial prediction (experimental)}
\label{sec:prediction}

The implementation includes two experimental steps which are not part of the file format. 
First, splats are sorted along a 30-bit Morton (Z-order) curve~\cite{morton1966}, 10 bits per axis. Second, each channel is replaced by the zigzag-mapped difference to the previous splat:
\begin{equation}
  z_i=\begin{cases} 2d_i, & d_i\ge 0,\\ -2d_i-1, & \text{otherwise,}\end{cases}
  \qquad d_i=q_i-q_{i-1}.
\end{equation}
The first splat is stored raw. Zigzag doubles the alphabet ($b$ bits become $b+1$), so with the 16-bit entropy-coder limit the delta path only applies up to 15-bit input, and the benchmark runs it for $b\le 11$. The sort permutation is not stored, since the order of splats in a 3DGS scene carries no meaning for rendering; a decoder obtains the same scene in a different order.

\section{Entropy Coding}

\subsection{Static per-channel rANS}
\label{sec:rans-static}

In this framework, each channel is coded independently with a byte-oriented range Asymmetric Numeral Systems (rANS) coder, based on the public-domain design of Giesen~\cite{duda2013,giesen}. The state is a 32-bit integer kept in $[2^{23},2^{31})$; renormalization emits or consumes exactly one byte per step. Symbols are encoded in reverse to allow the decoder reading them forward.

The probability model is a histogram of the channel's quantized codes, normalized to $M=2^s$ slots, with $s=\min(b+4,16)$. Normalization first reserves one slot for each symbol that occurs, so no observed symbol gets zero probability, then distributes the rest proportionally and gives leftovers to the largest fractional parts. The model is static: one table per channel, computed from the whole scene, with no adaptation. A decoder expands the table into a $2^s$-entry slot-to-symbol lookup, so each symbol costs one table read, a multiply-add and at most one byte read. This information is included in the bit-stream to enable successful decoding of information.

Entropy coding is lossless over the quantized codes. To ensure the entropy encoding and decoding works properly, one could check that the decoded codes equal the encoder's input.

\subsection{How rANS works}
\label{sec:rans-how}

rANS encodes a sequence of symbols into one large integer $x$. Frequent symbols grow $x$ only a little and rare symbols grow it a lot, so the number of bits needed to write $x$ down approaches the entropy of the data~\cite{shannon1948}. The coder needs the integer pair $(f_s,c_s)$ for each symbol $s$: its frequency out of $M=2^{s_{\mathrm{bits}}}$ slots, and the total frequency of all symbols before it (the cumulative frequency). Think of the slots $0,\dots,M-1$ as a number line divided into one interval per symbol, with width $f_s$.

\paragraph{Encoding} a symbol $s$ into state $x$:
\begin{equation}
  x' = \Big\lfloor \frac{x}{f_s}\Big\rfloor M + c_s + (x \bmod f_s).
\end{equation}
The term $\lfloor x/f_s\rfloor M$ scales $x$ by about $M/f_s=1/p_s$, which costs $\log_2(1/p_s)$ bits, the ideal cost of a symbol with probability $p_s$. The term $c_s+(x \bmod f_s)$ places the remainder inside the symbol's interval, so the step can be undone.

\paragraph{Decoding} reads the low bits of $x$ as a slot, finds which interval contains it, and reverses the step:
\begin{align}
  \mathrm{slot} &= x \bmod M,\\
  s &\ \text{such that}\ c_s \le \mathrm{slot} < c_s+f_s,\\
  x &= f_s \Big\lfloor \frac{x}{M}\Big\rfloor + \mathrm{slot} - c_s .
\end{align}
The symbol is recovered from the slot alone, which is why the decoder keeps a table from slot to symbol (Section~\ref{sec:rans-static}).

\paragraph{A worked example.} Take two symbols with $f_A=3$, $c_A=0$, $f_B=1$, $c_B=3$, so $M=4$ and $p_A=3/4$, $p_B=1/4$. Start with $x=8$ and encode $B$, then $A$ (Table~\ref{tab:rans-example}). The last symbol encoded is the first decoded, as in a stack. This is why the implementation feeds symbols in reverse order: the decoder then reads them forward.

\begin{table}[h]
\centering
\small
\begin{tabular}{@{}llrl@{}}
\toprule
Step & Computation & New $x$ & Growth \\
\midrule
encode $B$ & $\lfloor 8/1\rfloor\times4+3+0$ & 35 & $\times4.4$ (ideal 2 bits $=\times4$) \\
encode $A$ & $\lfloor 35/3\rfloor\times4+0+2$ & 46 & $\times1.3$ (ideal 0.42 bits $=\times1.33$) \\
decode & slot $=46\bmod4=2\in A$; $x=3\times11+2$ & 35 & gives $A$ \\
decode & slot $=35\bmod4=3\in B$; $x=1\times8+0$ & 8 & gives $B$ \\
\bottomrule
\end{tabular}
\caption{Encoding $B,A$ with $x=8$ and decoding them back.}
\label{tab:rans-example}
\end{table}

\paragraph{Keeping $x$ bounded.} $x$ would grow without limit, so the coder keeps it in a fixed range $[L,256L)$ with $L=2^{23}$, which fits a 32-bit register. Before encoding a symbol, if $x$ is too large for the step to stay in range, the encoder first emits the low byte of $x$ and shifts right by 8 bits. The decoder mirrors this: after each decode step, while $x<L$ it reads one byte and shifts it in. Exactly one byte moves per step, so the stream is byte-aligned and needs no bit manipulation. At the end the encoder writes the final 4-byte state, a fixed cost of 4 bytes per channel.

\paragraph{Why rANS here.} Unlike Huffman coding, rANS spends fractional bits per symbol, which matters for skewed distributions such as quantized opacity or SH coefficients where one code dominates. Unlike arithmetic coding, its inner loop is one division or multiply, one table lookup and a byte move. Two costs remain: probabilities are rounded to multiples of $1/M$, so a larger $M$ gives a closer fit (the reason for $s_{\mathrm{bits}}=b+4$, about 16 slots per symbol), and the decoder must be given the frequency table, which is the overhead to be measured.

\subsection{Why not CABAC}

Context-adaptive binary arithmetic coding (CABAC) is the entropy coder of the H.264/AVC and H.265/HEVC video standards~\cite{marpe2003,wiegand2003,sullivan2012}, and it is the natural point of comparison for a codec whose container borrows video-coding syntax. It works differently from our coder:
\begin{enumerate}
  \item \textbf{Binarization.} Each symbol is turned into a string of binary decisions (bins), for example a unary prefix followed by a fixed-length or Exp-Golomb suffix.
  \item \textbf{Context selection.} Each bin is assigned a context, a small adaptive probability estimate chosen from already-decoded neighbours or the bin's position.
  \item \textbf{Binary arithmetic coding.} The bin is coded with the context's current probability, using a range that is renormalized as bits are produced. Afterwards the context's probability is updated toward the bin just seen.
\end{enumerate}
Because the models adapt as decoding proceeds, CABAC needs no transmitted tables, and context choice can exploit correlations that our static per-channel histograms ignore. Three practical considerations favour rANS for this codec:

\emph{Simplicity of decoding.} CABAC is a binary coder: each $b$-bit symbol must first be binarized and then decoded bin by bin, with a context selected and its probability state updated after every bin. An rANS decoder recovers a whole symbol in one step: it takes the low $\mathit{sbits}$ bits of the state as a slot, looks up the symbol, updates the state with one multiply and an add, and reads a byte only when the state falls below its lower bound. No division, binarization or context logic is needed.

\emph{Throughput.} CABAC decoding is inherently serial, since each bin depends on the range and context state left by the previous one; this is a well-known bottleneck in video decoders. rANS has a single integer state per stream, so several independent streams can be interleaved and decoded in parallel with SIMD or on a GPU. This suits splat data, where each channel holds millions of symbols.

\emph{Easier implementation.} rANS cleanly separates modelling from coding: the frequency table is the whole model, and one generic routine of a few dozen lines codes every channel. CABAC ties the coder to binarization schemes and context-selection rules designed for video syntax elements, which would have to be redesigned for splat attributes, and its adaptive state makes encoder and decoder harder to keep in exact agreement.

\paragraph{Licensing considerations.} CABAC is specified in video standards whose implementations have generally been licensed through patent pools, and some of that coverage remains in force. We have not reviewed the current patent status and this report is not legal advice; the point is that the codec's goal is easier to meet when the entropy coder has none of that history. rANS was released into the public domain by its inventor~\cite{duda2013}, and our implementation follows a public-domain reference design (Giesen's \code{ryg\_rans}). 

\paragraph{Technical consequences of the choice.}
\begin{itemize}
  \item We give up adaptivity, so the frequency tables stay in the file and cost about 20\% of its size (Section~\ref{sec:experiments}).
  \item We give up context modelling, so correlations between channels or neighbouring splats are not exploited by the entropy coder.
  \item We keep a fast decoder: one table lookup and a byte move per symbol, not several serial bin decisions.
\end{itemize}
Both missing capabilities can be added without CABAC. Context-conditioned frequency models work with rANS (JPEG~XL does this~\cite{alakuijala2019}), and adaptive models can be built on it as well, and a generic adaptive binary range coder of the kind used in open-source compressors is an alternative if a binary coder is wanted. We leave this for future work or for further exploration.

\section{High-Level Syntax (HLS) and Bitstream}

\subsection{NAL-unit container}
\label{sec:nal}

The file is a sequence of units, each with a 5-byte header (\code{nal\_type} as uint8, \code{payload\_size} as uint32). A decoder skips any unit type it does not know by reading \code{payload\_size}.

\begin{table}[h]
\centering
\small
\begin{tabular}{@{}llp{9.3cm}@{}}
\toprule
Unit & Type & Content \\
\midrule
START   & \code{0x01} & Magic ``3DGS'', version 1, empty payload \\
SPS     & \code{0x02} & 23 B: numPoints, shDegree, quantScheme, entropyScheme, preprocFlags, $7\times$ attribute bit depth, 64-bit creation timestamp \\
CAU     & \code{0x10} & One attribute: type, sequence number, channel count, scaleBits, then per channel lo, hi, sparse (symbol, freq) table and rANS bytes \\
SIDECAR & \code{0x20} & Optional; type ROT\_DROP carries the dropped-quaternion index per splat \\
END     & \code{0xFF} & Empty payload \\
\bottomrule
\end{tabular}
\caption{NAL unit types.}
\end{table}

\begin{figure}[t]
\centering
\resizebox{\linewidth}{!}{%
\begin{tikzpicture}[
  unit/.style={draw=black!55,rounded corners=3pt,minimum width=4.2cm,align=left,inner xsep=8pt,font=\small},
  mainu/.style={unit,draw=accent,fill=accent!12,very thick},
  optu/.style={unit,dashed},
  field/.style={minimum width=7.4cm,minimum height=0.56cm,inner xsep=4pt,anchor=north west,font=\small,align=left},
  ftype/.style={font=\footnotesize,text=black!60,anchor=east}]
  \node[unit,minimum height=1.1cm,anchor=north west] (u1) at (0,0) {\textbf{START}\\[-1pt]{\footnotesize magic 3DGS, version 1}};
  \node[unit,minimum height=1.1cm,anchor=north west] (u2) at (0,-1.4) {\textbf{SPS}\\[-1pt]{\footnotesize 23 B: counts, bit depths}};
  \node[mainu,minimum height=1.5cm,anchor=north west] (u3) at (0,-2.8) {\textbf{CAU $\times$ 7}\\[-1pt]{\footnotesize positions, normals, colours,}\\[-2pt]{\footnotesize SH, opacity, scales, rotation}};
  \node[optu,minimum height=1.1cm,anchor=north west] (u4) at (0,-4.6) {\textbf{SIDECAR} (optional)\\[-1pt]{\footnotesize ROT\_DROP, 1 B per splat}};
  \node[unit,minimum height=1.1cm,anchor=north west] (u5) at (0,-6.0) {\textbf{END}\\[-1pt]{\footnotesize empty payload}};
  \draw[rounded corners=3pt,draw=black!55] (5.6,0.1) rectangle (13.6,-7.3);
  \node[anchor=north west,font=\small\bfseries] at (5.8,-0.1) {One CAU unit on disk};
  \foreach \i/\name/\sz in {0/{\code{nal\_type} 0x10, \code{payload\_size}}/{1 B + 4 B},
                            1/{\code{cau\_type}}/{1 B},
                            2/{\code{sequence\_num}}/{2 B},
                            3/{\code{numChannels}}/{1 B},
                            4/{\code{scaleBits}}/{1 B}} {
    \node[field] at (5.8,{-0.8-0.58*\i}) {\name};
    \node[ftype] at (13.4,{-1.08-0.58*\i}) {\sz};
  }
  \draw[rounded corners=3pt,draw=accent,fill=accent!12,very thick] (5.8,-3.8) rectangle (13.4,-7.1);
  \node[anchor=north west,font=\small\bfseries] at (6.0,-3.9) {Repeated for each channel};
  \foreach \i/\name/\sz in {0/{\code{lo}, \code{hi} (dequantization range)}/{2 $\times$ float32},
                            1/{\code{numActive}}/{uint32},
                            2/{(symbol, freq) pairs}/{numActive $\times$ (2 B + 4 B)},
                            3/{\code{bitstreamSize}}/{uint32},
                            4/{rANS bytes}/{bitstreamSize bytes}} {
    \node[font=\small,anchor=north west] at (6.0,{-4.45-0.5*\i}) {\name};
    \node[ftype] at (13.2,{-4.7-0.5*\i}) {\sz};
  }
  \draw[-{Stealth[length=2mm]},draw=black!55] (u3.east) -- (5.6,-3.55);
\end{tikzpicture}}
\caption{File layout (left) and the contents of one compressed attribute unit (right). Every unit after START begins with a type byte and a 32-bit size, which is what lets a reader skip unknown units.}
\label{fig:layout}
\end{figure}
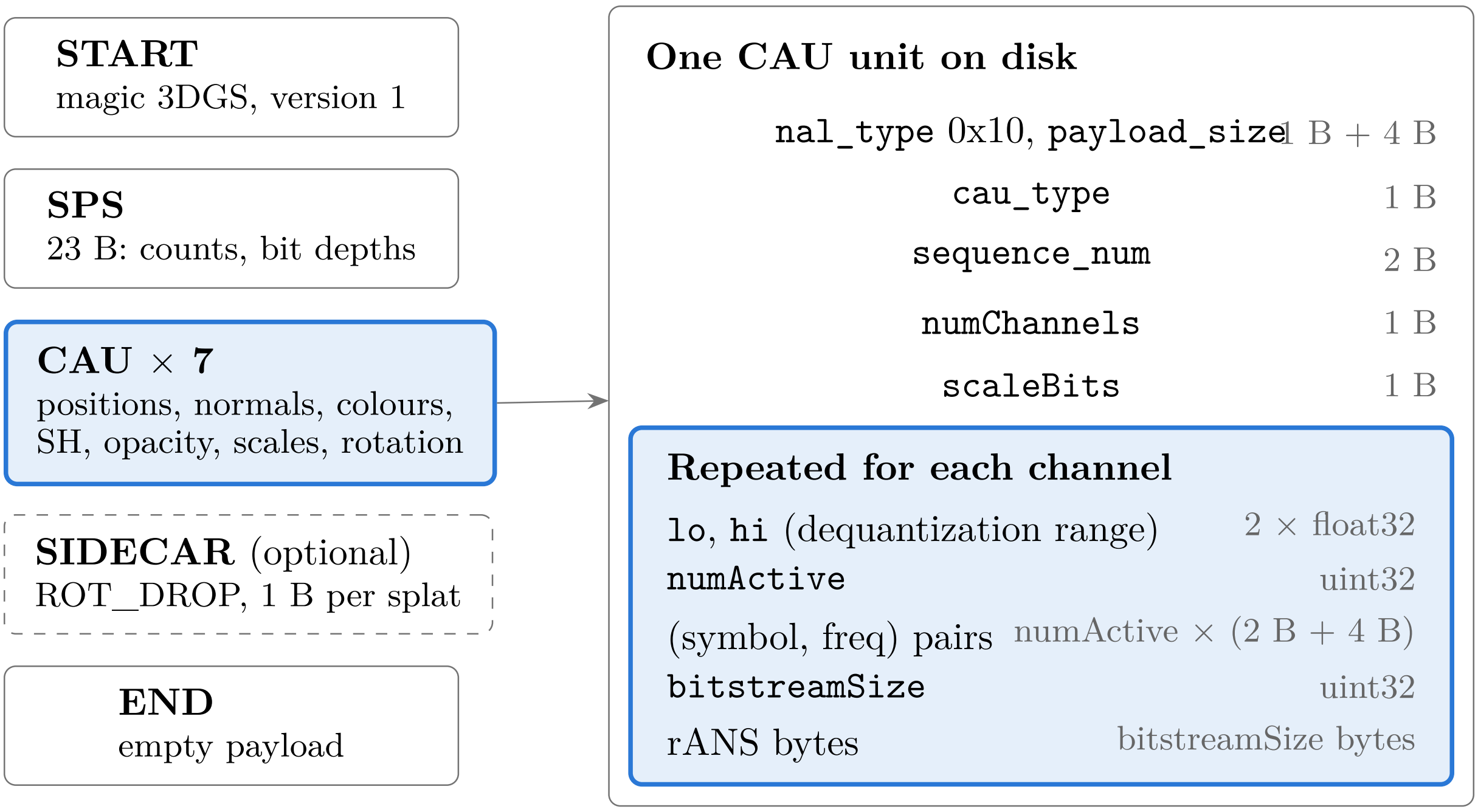

The SPS must precede all CAUs. A CAU is addressed by the pair (type, sequence number). The code always writes sequence 1, but the pair allows several chunks per attribute, which could carry tiles or levels of detail without changing the syntax. The frequency table is stored sparsely as 6 bytes (uint16 symbol, uint32 frequency) per symbol that occurs; the cumulative table is rebuilt at load.  The main pipeline uses \code{writeStream} and \code{readStream}.

\subsection{Byte-level layout}
\label{sec:bytes}

All integers are little-endian and nothing is padded or aligned. Every unit except START starts with the 5-byte header from Section~\ref{sec:nal}, and \code{payload\_size} counts only the bytes after that header.

\begin{table}[h]
\centering
\small
\begin{tabular}{@{}llll@{}}
\toprule
Unit & Header & Payload & Total \\
\midrule
START   & 6 B + 4 B size field & 0 B & 10 B \\
SPS     & 5 B & 23 B & 28 B \\
CAU     & 5 B & 5 B + $\sum_{\text{channels}}(16\,\mathrm{B}+6\,\mathrm{B}\times\mathrm{numActive}+\text{stream})$ & variable \\
SIDECAR & 5 B & 1 B type + 1 B per splat (ROT\_DROP) & 6 B + numPoints \\
END     & 5 B & 0 B & 5 B \\
\bottomrule
\end{tabular}
\caption{Unit sizes. START has a 6-byte prefix (magic 4 B, version 1 B, \code{nal\_type} 1 B) followed by a 4-byte zero size field.}
\end{table}

The SPS payload has a fixed 23-byte layout:

\begin{table}[h]
\centering
\small
\begin{tabular}{@{}rlll@{}}
\toprule
Offset & Size & Field & Meaning \\
\midrule
0  & 4 B & \code{numPoints}     & int32, number of Gaussians \\
4  & 1 B & \code{shDegree}      & 0 to 3 \\
5  & 1 B & \code{quantScheme}   & 0 none, 1 uniform, 2 per-attribute (informational) \\
6  & 1 B & \code{entropyScheme} & 0 none, 1 rANS \\
7  & 1 B & \code{preprocFlags}  & bit 0: smallest-three active \\
8  & 7 B & \code{attrBits[7]}   & bit depth per attribute, in CAU type order \\
15 & 8 B & \code{creation\_ts}  & uint64 milliseconds since the Unix epoch \\
\bottomrule
\end{tabular}
\caption{SPS payload fields. The decoder reads bit depths directly and does not branch on \code{quantScheme}.}
\end{table}

The fixed overhead of a file is small, and nearly all of the non-payload bytes are frequency tables. With $C$ channels in total, $A$ the sum of \code{numActive} over all channels, and $S$ the total rANS stream bytes:
\begin{equation}
  \text{file\_bytes} = 10 + 28 + 5 + 7\times 10 + 16\,C + 6\,A + S + \text{sidecar\_bytes}.
\end{equation}
The first terms are START, SPS and END; the $7\times10$ covers the 5-byte unit header plus the 5-byte CAU header of each of the seven CAUs. As a check, the NORMALS unit of the test scene has three channels that are each constant, so each has $\mathrm{numActive}=1$ and a 4-byte stream (the final rANS state only): $5+3\times(16+6+4)=83$\,B, which matches the example in \code{HLS.md}.

Two consequences follow. The $6A$ term is what makes the tables expensive for 16-bit positions, where each channel can have tens of thousands of distinct symbols. 

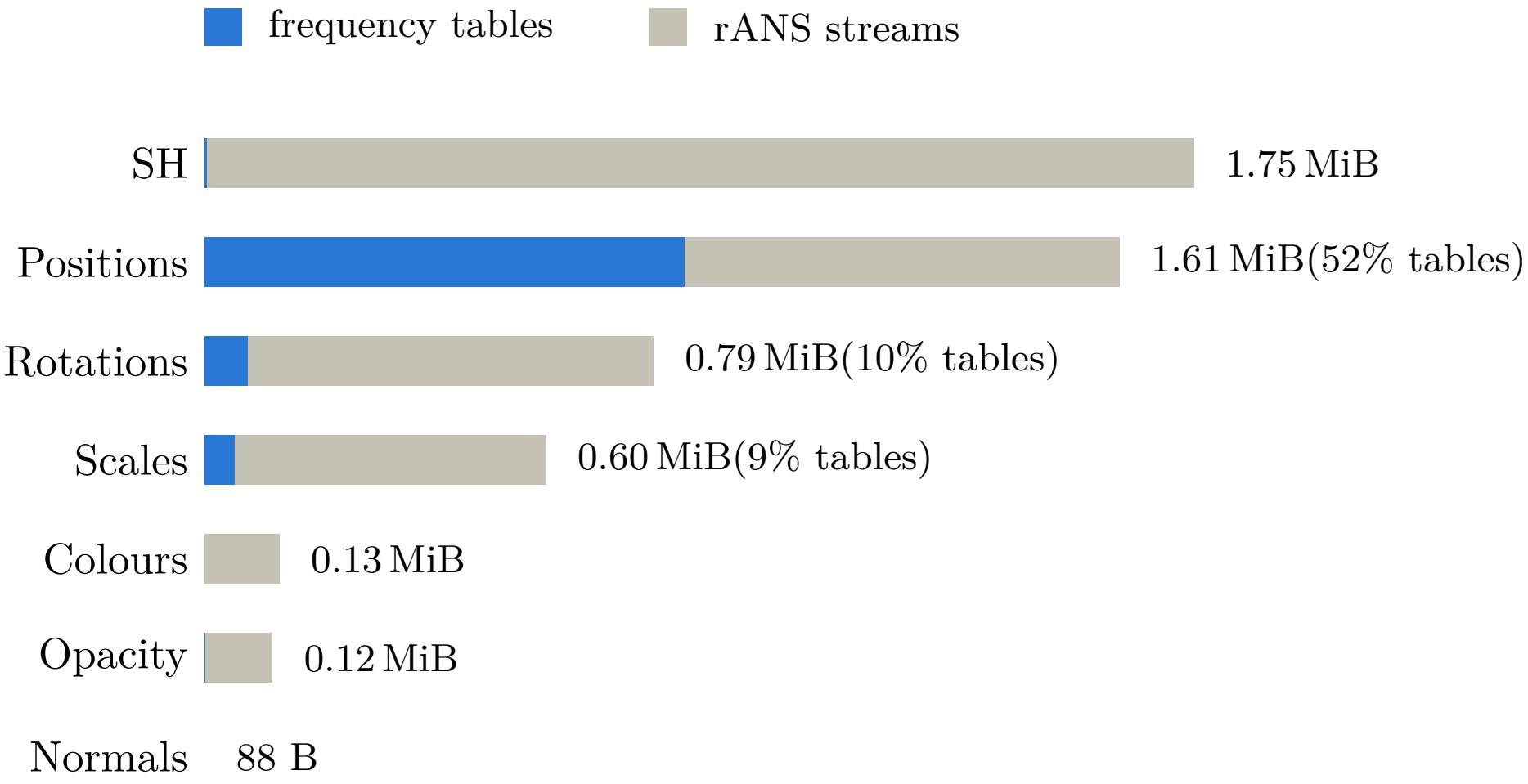
\begin{figure}[t]
\centering
\begin{tikzpicture}[x=1cm,y=1cm,font=\small]
  \def\barrow#1#2#3#4#5{%
    \node[anchor=east] at (0,#1) {#5};
    \fill[accent] (0,{#1-0.2}) rectangle (#2,{#1+0.2});
    \fill[muted]  (#2,{#1-0.2}) rectangle ({#2+#3},{#1+0.2});
    \node[anchor=west,font=\footnotesize] at ({#2+#3+0.12},#1) {#4};}
  \barrow{0}{0.019}{7.981}{1.75\MiB}{SH}
  \barrow{-0.8}{3.879}{3.515}{1.61\MiB (52\% tables)}{Positions}
  \barrow{-1.6}{0.352}{3.276}{0.79\MiB (10\% tables)}{Rotations}
  \barrow{-2.4}{0.242}{2.517}{0.60\MiB (9\% tables)}{Scales}
  \barrow{-3.2}{0.001}{0.603}{0.13\MiB}{Colours}
  \barrow{-4.0}{0.006}{0.542}{0.12\MiB}{Opacity}
  \node[anchor=east] at (0,-4.8) {Normals};
  \node[anchor=west,font=\footnotesize] at (0.12,-4.8) {88 B};
  \fill[accent] (0,0.95) rectangle (0.3,1.25);
  \node[anchor=west,font=\footnotesize] at (0.38,1.1) {frequency tables};
  \fill[muted] (3.6,0.95) rectangle (3.9,1.25);
  \node[anchor=west,font=\footnotesize] at (3.98,1.1) {rANS streams};
\end{tikzpicture}
\caption{Bytes per attribute unit in the test scene's base file (no smallest-three), split into frequency tables and rANS streams. Frequency tables are 0.98\MiB{} of the 5.01\MiB{} in the seven attribute units, about 20\%; the positions unit holds 86\% of all table bytes. Unit and channel headers (under 1\,KB per unit) are too thin to see. Measured from the written \code{.3dgc} file, 139,410 splats.}
\label{fig:bytes}
\end{figure}

\subsection{Sidecar: in-band or out-of-band}

A design question for any side information is whether it travels inside the stream (in-band) or separately, as a second file or channel (out-of-band). Video systems use both: H.264 parameter sets can be sent in-band, or out-of-band in the container's configuration record.

We keep the smallest-three sidecar in-band. The ROT\_DROP bytes are not optional metadata: when \code{preprocFlags} bit 0 is set, the rotations cannot be rebuilt without them. A separate file can be lost or paired with the wrong scene, and its length and order are only meaningful for one specific splat list, so keeping it in the same file makes the scene self-contained and a single write atomic. The unit framing also already gives us skip-by-size for free. Out-of-band delivery suits data a decoder may ignore, such as annotations or previews, which is not the case here.

\begin{figure}[t]
\centering
\resizebox{\linewidth}{!}{%
\begin{tikzpicture}[
  chip/.style={draw=black!55,rounded corners=2pt,minimum width=1.05cm,minimum height=0.62cm,font=\scriptsize,inner sep=1pt},
  hot/.style={chip,draw=accent,fill=accent!12,very thick},
  lab/.style={font=\footnotesize\bfseries,text=black!60,anchor=west}]
  \node[lab] at (0,0.9) {OUT-OF-BAND (alternative, not used)};
  \draw[rounded corners=3pt,draw=black!55] (0,-0.5) rectangle (5.0,0.5);
  \node[chip] at (0.7,0) {START};
  \node[chip] at (1.85,0) {SPS};
  \node[chip,minimum width=1.5cm] at (3.1,0) {CAU $\times$ 7};
  \node[chip] at (4.3,0) {END};
  \node[font=\scriptsize,text=black!60,anchor=north west] at (0,-0.55) {\code{.3dgc} file};
  \draw[dashed,draw=black!55] (5.0,0) -- (7.6,0);
  \draw[rounded corners=3pt,draw=black!55] (7.6,-0.5) rectangle (9.7,0.5);
  \node[hot,minimum width=1.7cm] at (8.65,0) {SIDECAR};
  \node[font=\scriptsize,text=black!60,anchor=north west] at (7.6,-0.55) {separate file};
  \node[font=\scriptsize,text=black!60,anchor=west,align=left] at (10.0,0) {can be lost or\\mismatched};
  \node[lab] at (0,-2.0) {IN-BAND, TODAY (implemented)};
  \foreach \i/\t in {0/START,1/SPS,2/POS,3/NRM,4/COL,5/SH,6/OPA,7/SCL,8/ROT} {
    \node[chip] at ({0.55+1.15*\i},-2.9) {\t};}
  \node[hot] at ({0.55+1.15*9},-2.9) {SIDECAR};
  \node[chip] at ({0.55+1.15*10},-2.9) {END};
  \draw[draw=black!55] (2.3,-3.35) -- (2.3,-3.5) -- ({0.55+1.15*8+0.5},-3.5) -- ({0.55+1.15*8+0.5},-3.35);
  \node[font=\scriptsize,text=black!60] at ({(2.3+0.55+1.15*8+0.5)/2},-3.75) {one CAU per attribute type};
  \node[lab] at (0,-4.6) {IN-BAND, PROPOSED (not implemented)};
  \foreach \i/\t in {0/START,1/SPS,2/POS,3/NRM,4/COL,5/SH,6/OPA,7/SCL} {
    \node[chip] at ({0.55+1.15*\i},-5.5) {\t};}
  \node[hot] at ({0.55+1.15*8},-5.5) {ROT\_DROP};
  \node[chip] at ({0.55+1.15*9},-5.5) {ROT};
  \node[chip] at ({0.55+1.15*10},-5.5) {END};
  \node[font=\scriptsize,text=black!60,anchor=west] at (0,-6.2) {ROT\_DROP becomes a CAU type with a sequence number, placed before ROT.};
  \node[font=\scriptsize,text=black!60,anchor=west] at (0,-6.7) {POS, NRM, COL, SH, OPA, SCL, ROT = positions, normals, colours, SH, opacity, scales, rotation.};
\end{tikzpicture}}
\caption{Three ways to carry the rotation-index side information. We use the middle layout; the third is a proposed change.}
\label{fig:sidecar}
\end{figure}
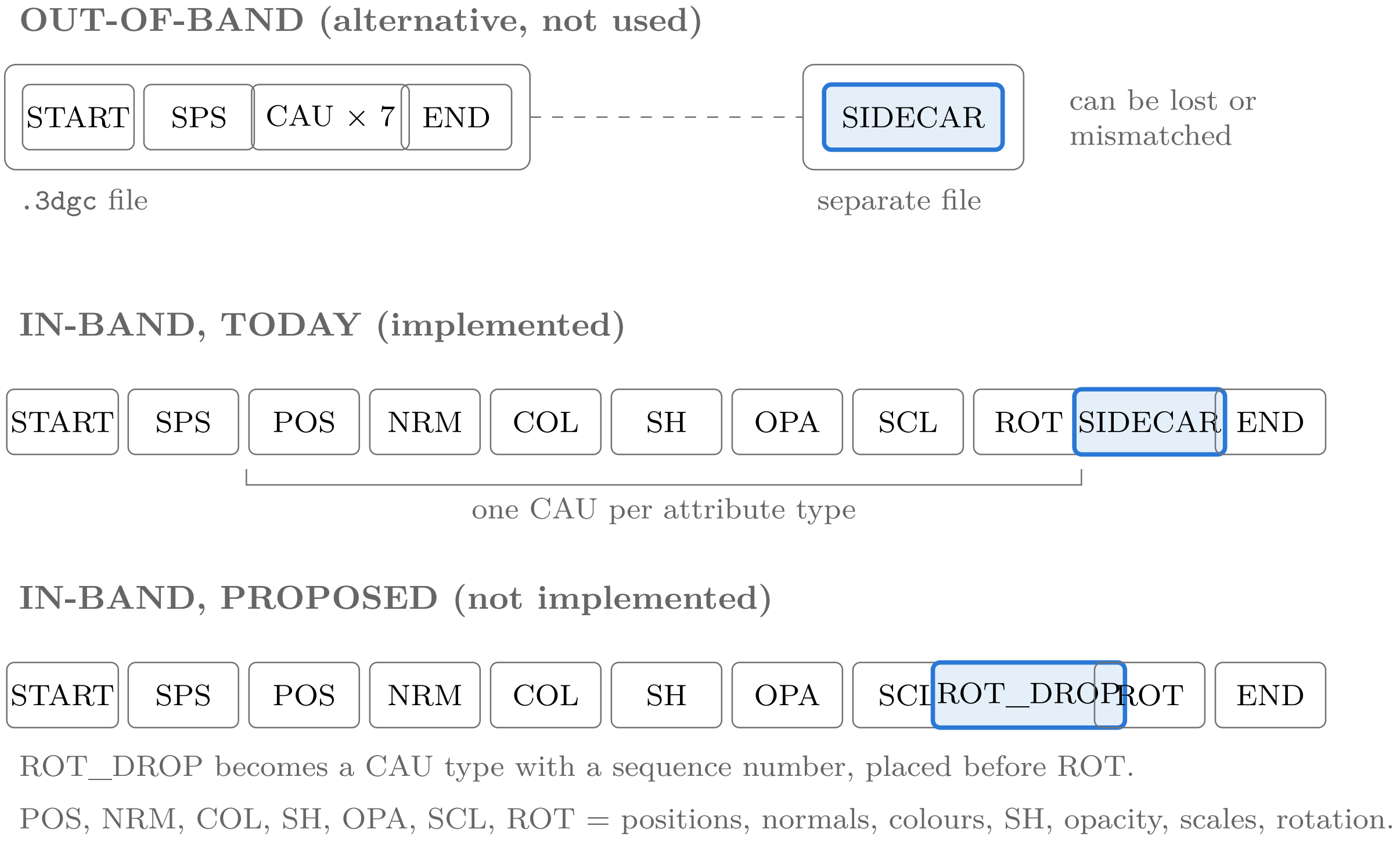

The current sidecar is simple and three changes would improve it.
\begin{enumerate}
  \item \textbf{Pack the index.} Each index needs 2 bits but occupies a byte. For example, packing four per byte would shrink example scene index from 139,410\,B to about 34,900\,B.
  \item \textbf{Entropy-code.} Making ROT\_DROP a CAU type with its own 4-symbol frequency table would reuse the existing rANS machinery and could shrink it further if the dropped index is skewed; we have not measured the distribution.
  \item \textbf{Tie it to chunks.} The CAU sequence number is reserved for tiling and level of detail, but the sidecar has none. If a scene is split into chunks, each chunk needs its own rotation indices, so the sidecar must carry the same (type, sequence number) address as the CAUs it belongs to. It would also be better placed before the ROTATIONS CAU than after all CAUs, so a streaming decoder knows how to interpret the rotations as they arrive.
\end{enumerate}

\section{Properties}

The codec is lossy only at the quantizer; everything after it can be checked for exact reconstruction. The properties below follow from the code.

\begin{itemize}
  \item \textbf{Bounded error.} Each value is reconstructed within half a quantization step of its channel range. The error bound is known from the SPS bit depths and per-channel ranges alone.
  \item \textbf{Exact entropy stage.} Decoded codes equal encoded codes. The encoder normalizes frequencies in double precision, but the decoder uses the tables stored in the file, so encoder and decoder cannot drift apart.
  \item \textbf{Channel independence.} Channels have separate tables and separate rANS streams, so a scene with 59 to 62 channels (SH degree 3, with or without the all-zero normals) decodes as that many independent jobs. No decoder state crosses channels.
  \item \textbf{Integer-only entropy decode.} The decoder needs a table lookup, one 32-bit multiply-add and byte reads. Floating point appears only in dequantization (one multiply-add per value) and in quaternion reconstruction.
  \item \textbf{Forward compatibility.} Unknown NAL types, unknown sidecar types, extra SPS bytes and unset preprocessing flag bits are ignored by design.
  \item \textbf{Side-information cost.} Static sparse tables cost up to 6 bytes per distinct symbol per channel. For 16-bit positions this is the dominant overhead: the 5.01\MiB{} file is 0.98\MiB{} larger than the 4.02\MiB{} sum of rANS payloads.
  \item \textbf{Decoder memory.} The slot lookup table is $2^s$ entries of 2 bytes per channel, up to 128\,KiB when $s=16$, and can be reused across channels.
\end{itemize}

Limits of the format as implemented: there is no checksum, a channel is one monolithic stream with no random access inside it, and unit sizes are 32-bit.

\subsection*{Hardware considerations}

The design choices (fixed-width state, byte-granular renormalization, per-channel independence, small fixed-size headers) were made with hardware decoding in mind. No hardware implementation has been built or synthesized, and this report makes no throughput or area claims.

\section{Experiments}
\label{sec:experiments}

An example scene was taken for experimentation. The per-attribute configuration with smallest-three reaches a 4.99\MiB{} file, 6.6$\times$ smaller than the 32.97\MiB{} float32 scene, and the round trip through the file reproduces the quantized codes exactly. All numbers come from a single scene (\code{cactus\_splat3\_30kSteps\_142k\_splats.ply}: 139,410 Gaussians, SH degree 3), produced by running \code{3dgscomp} on it. Sizes are MiB of coded data. ``Payload'' counts rANS bytes only; ``file'' is the on-disk size with headers and frequency tables. The full benchmark, including every variant below, ran in 1.7\,s on one core of a Mac.

\begin{table}[h]
\centering
\small
\begin{tabular}{@{}lrrc@{}}
\toprule
Configuration & Size (MiB) & Ratio vs raw & Position max error \\
\midrule
Raw float32 & 32.97 & 1.0$\times$ & n/a \\
Uniform 8-bit, packed & 8.24 & 4.0$\times$ & $4.96\times10^{-3}$ \\
Uniform 8-bit + rANS (payload) & 6.35 & 5.2$\times$ & $4.96\times10^{-3}$ \\
Uniform 8-bit + Morton + delta + rANS (payload) & 6.18 & 5.3$\times$ & $4.96\times10^{-3}$ \\
Uniform 4-bit + rANS (payload) & 2.44 & 13.5$\times$ & $8.43\times10^{-2}$ \\
Per-attribute, packed & 5.92 & 5.6$\times$ & $1.96\times10^{-5}$ \\
Per-attribute + rANS (payload) & 4.02 & 8.2$\times$ & $1.96\times10^{-5}$ \\
Per-attribute + smallest-three + rANS (payload) & 3.88 & 8.5$\times$ & $1.96\times10^{-5}$ \\
Per-attribute + rANS, \textbf{file} & 5.01 & 6.6$\times$ & $1.96\times10^{-5}$ \\
Per-attribute + smallest-three + rANS, \textbf{file} & 4.99 & 6.6$\times$ & $1.96\times10^{-5}$ \\
\bottomrule
\end{tabular}
\caption{Size and position error for each pipeline variant on the test scene.}
\label{tab:results}
\end{table}

Findings:
\begin{itemize}
  \item Entropy coding alone removes 23\% of the 8-bit packed size and 32\% of the per-attribute packed size, because quantized codes are far from uniform.
  \item Morton ordering plus delta coding gains 2.6\% at 8 bits and 3.2\% at 4 bits, and loses at 2 bits (0.93\MiB{} without delta, 1.07\MiB{} with). With a static per-channel model, much of what neighbouring splats share is already captured by the marginal histogram.
  \item Smallest-three saves 0.14\MiB{} of payload (3.6\%) but adds 1 byte per splat of sidecar (0.13\MiB), so the file shrinks only from 5.01 to 4.99\MiB. The transform pays off only if the dropped-index sidecar is itself entropy-coded or if the saving per channel is larger than in this scene.
  \item Frequency tables and headers are 20\% of the per-attribute file (0.98 of 5.01\MiB). Reducing this overhead is the largest single opportunity visible in these numbers.
\end{itemize}
Position max error is the only fidelity measure reported. It is not a rendering metric.

\section{Limitations}
\label{sec:limits}

The results here show that a simple quantize-and-rANS codec with a skippable-unit container reaches 6.6$\times$ on one scene; they do not yet establish rate--distortion performance. Known gaps:
\begin{itemize}
  \item \textbf{No perceptual evaluation.} There is no PSNR, SSIM or LPIPS comparison of renders from original and decoded scenes, and no rate--distortion curve. Bit depths are hand-set.
  \item \textbf{One scene.} All measurements use a single 139k-splat scene.
  \item \textbf{No baselines.} The tutorial does not compare against published 3DGS compressors such as SPZ~\cite{spz} or the methods in~\cite{lee2024,niedermayr2024,fan2023}.
  \item \textbf{Prediction not in the format.} Morton sorting and delta coding are benchmarked but not signalled in the SPS or written to the stream.
  \item \textbf{Table overhead.} Static sparse tables are 20\% of the file. Candidates are coarser or parametric models, entropy-coded tables, or sharing tables across channels.
  \item \textbf{No context modelling or adaptivity.} Channels are coded independently with static tables; correlations between channels (for example SH coefficients of one splat) are not exploited by the entropy coder. Adaptive rANS models or a patent-neutral binary range coder are the royalty-free routes (Section~\ref{sec:rans-how}).
  \item \textbf{No vector quantization or pruning.} Both are common in the 3DGS compression literature~\cite{lee2024,niedermayr2024,fan2023} and are orthogonal to this design.
 
\end{itemize}

For an enthusiast to continue a second SPS field set for prediction mode, an integrity checksum, and a rate--distortion evaluation on standard scenes are the next steps one could look into.

\section*{Reproducibility}

The code builds with CMake 3.18 or later and a C++17 compiler; tinyply is fetched automatically. Running \code{./build/3dgscomp scene.ply [out.3dgc]} prints the table of results above and writes the \code{.3dgc} files and decoded PLYs next to the output path.

\section*{Acknowledgment}

I would like to thank my friend and former colleague, Dr. Maciej Pedzisz for reviewing the initial draft and providing useful comments on improving the manuscript.



\begin{thebibliography}{99}
\bibitem{kerbl2023} B.~Kerbl, G.~Kopanas, T.~Leimk\"uhler, G.~Drettakis. 3D Gaussian Splatting for Real-Time Radiance Field Rendering. \emph{ACM Transactions on Graphics (SIGGRAPH)} 42(4), 2023.
\bibitem{tinyply} D.~Diakopoulos. tinyply: a C++11 PLY parsing library. \url{https://github.com/ddiakopoulos/tinyply}
\bibitem{fiedler2015} G.~Fiedler. Snapshot Compression (smallest-three quaternion encoding). Gaffer On Games, 2015.
\bibitem{morton1966} G.~M.~Morton. A Computer Oriented Geodetic Data Base and a New Technique in File Sequencing. IBM Ltd., Ottawa, 1966.
\bibitem{duda2013} J.~Duda. Asymmetric numeral systems: entropy coding combining speed of Huffman coding with compression rate of arithmetic coding. arXiv:1311.2540, 2013.
\bibitem{giesen} F.~Giesen. ryg\_rans: public-domain range Asymmetric Numeral Systems implementation. \url{https://github.com/rygorous/ryg_rans}
\bibitem{shannon1948} C.~E.~Shannon. A Mathematical Theory of Communication. \emph{Bell System Technical Journal} 27, 1948.
\bibitem{marpe2003} D.~Marpe, H.~Schwarz, T.~Wiegand. Context-based adaptive binary arithmetic coding in the H.264/AVC video compression standard. \emph{IEEE Transactions on Circuits and Systems for Video Technology} 13(7), 2003.
\bibitem{wiegand2003} T.~Wiegand, G.~J.~Sullivan, G.~Bj{\o}ntegaard, A.~Luthra. Overview of the H.264/AVC video coding standard. \emph{IEEE Transactions on Circuits and Systems for Video Technology} 13(7), 2003.
\bibitem{sullivan2012} G.~J.~Sullivan, J.-R.~Ohm, W.-J.~Han, T.~Wiegand. Overview of the High Efficiency Video Coding (HEVC) standard. \emph{IEEE Transactions on Circuits and Systems for Video Technology} 22(12), 2012.
\bibitem{alakuijala2019} J.~Alakuijala et al. JPEG XL next-generation image compression architecture and coding tools. \emph{Proc. SPIE Applications of Digital Image Processing XLII}, 2019.
\bibitem{spz} Niantic Labs. SPZ: a file format for 3D Gaussian splats. \url{https://github.com/nianticlabs/spz}
\bibitem{lee2024} J.~C.~Lee, D.~Rho, X.~Sun, J.~H.~Ko, E.~Park. Compact 3D Gaussian Representation for Radiance Field. \emph{IEEE/CVF Conference on Computer Vision and Pattern Recognition (CVPR)}, 2024.
\bibitem{niedermayr2024} S.~Niedermayr, J.~Stumpfegger, R.~Westermann. Compressed 3D Gaussian Splatting for Accelerated Novel View Synthesis. \emph{IEEE/CVF Conference on Computer Vision and Pattern Recognition (CVPR)}, 2024.
\bibitem{fan2023} Z.~Fan, K.~Wang, K.~Wen, Z.~Zhu, D.~Xu, Z.~Wang. LightGaussian: Unbounded 3D Gaussian Compression with 15x Reduction and 200+ FPS. arXiv:2311.17245, 2023.
\end{thebibliography}
\end{document}